\documentclass[11pt]{article}
\usepackage[a4paper,margin=0.82in]{geometry}
\usepackage{amsmath,amssymb,amsthm,mathtools,bm,mathrsfs}
\usepackage{graphicx,booktabs,enumitem,microtype,array,xcolor}
\usepackage{tikz}
\usetikzlibrary{arrows.meta,positioning,calc,fit,shapes.geometric,matrix}
\usepackage{pgfplots}
\pgfplotsset{compat=1.18}
\tikzset{schematic/.style={font=\small,>=Latex,thick}, schemabox/.style={draw,rounded corners,align=center,minimum height=8mm,inner sep=3pt}, schemeline/.style={draw,-{Latex[length=2mm]}}}
\usepackage{placeins}
\usepackage{hyperref}
\usepackage[capitalize,noabbrev]{cleveref}
\usepackage[numbers,sort&compress]{natbib}
\hypersetup{colorlinks=true,linkcolor=blue,citecolor=blue,urlcolor=blue}

\newcommand{\address}[1]{\\[-1mm]\small #1}

\newcommand{\ead}[1]{\\[-1mm]\small\href{mailto:#1}{#1}}

\newcommand{\R}{\mathbb R}

\newcommand{\Pcal}{\mathcal P}

\newcommand{\Sspl}{\mathcal S}

\newcommand{\rank}{\operatorname{rank}}

\newcommand{\coker}{\operatorname{coker}}

\newcommand{\reg}{\operatorname{reg}}

\newcommand{\eps}{\varepsilon}

\newtheorem{theorem}{Theorem}[section]

\newtheorem{proposition}[theorem]{Proposition}

\newtheorem{corollary}[theorem]{Corollary}
\theoremstyle{definition}

\newtheorem{definition}[theorem]{Definition}

\theoremstyle{remark}

\newtheorem{remark}[theorem]{Remark}
\title{Mayer--Vietoris and Stability of Planar Spline Dimensions}
\author{Yicheng Xiao\address{School of Mathematical Sciences, University of Science and Technology of China, Hefei 230026, Anhui, China}\ead{xyc2019p@mail.ustc.edu.cn}}
\date{}
\begin{document}
{\hfuzz=20pt\maketitle}
\begin{abstract}
\raggedright
We develop a degree-wise sheaf and Mayer--Vietoris method for dimension defects of bivariate polynomial splines on a straight-line triangulated disk. Following Yuan's face-poset framework, we place the truncated polynomial modules on triangles, edge quotients, and vertex quotients of the lower Alexandrov space. Global sections recover the ordinary spline space, while the construction remains meaningful without choosing a dual cell decomposition. For a cover $K=U\cup V$ by subcomplexes, the restriction-difference map $\phi_d$ controls gluing. Under the explicit degree-$d$ hypothesis $H^1(U,\Sspl_d^r)=H^1(V,\Sspl_d^r)=0$, its kernel is the global spline space and its cokernel is the first obstruction group. With a dual-cell identification, this obstruction agrees degree by degree with the first homology of the Billera--Schenck--Stillman complex and hence with the Schumaker correction. We further filter a complex by boundary-directed pieces. The successive restriction cokernels give a filtration of the obstruction and bound the last nonzero correction. For the finite-length correction module, this last degree is its regularity and stabilization starts one degree later. The resulting statements reduce selected geometric jump questions to exact rank computations while keeping all acyclicity and duality assumptions visible. The cited Wu--Deng and Zheng--Deng--Wu families are used as benchmark examples; no classification of all jump loci is claimed.
\fussy
\end{abstract}

\section{Introduction}
Let $K$ be a finite straight-line triangulation of a polygonal disk and let $p$ be a legal realization of its vertices. For integers $d,r\ge 0$, write
\[
 S_d^r(K,p)=\{s\in C^r(|K|):s|_\tau\in\Pcal_d(\tau)\text{ for every }\tau\in K_2\}.
\]
Even when the combinatorics and the local smoothness order are fixed, this dimension can change with the supporting lines of the interior edges. Local direction multiplicities explain the Schumaker lower count \citep{Schumaker1979,Schumaker1984}, but they do not in general see compatibility relations running around several vertices. The Wu--Deng and Zheng--Deng--Wu examples make this distinction concrete. A local block can lose rank at one realization, while a second realization with the same local direction data can acquire a purely global defect. We therefore need a formulation that keeps local quotients, global gluing, and degree dependence in the same finite-dimensional object.

\begin{figure}[!ht]
\centering
\includegraphics[width=.78\linewidth]{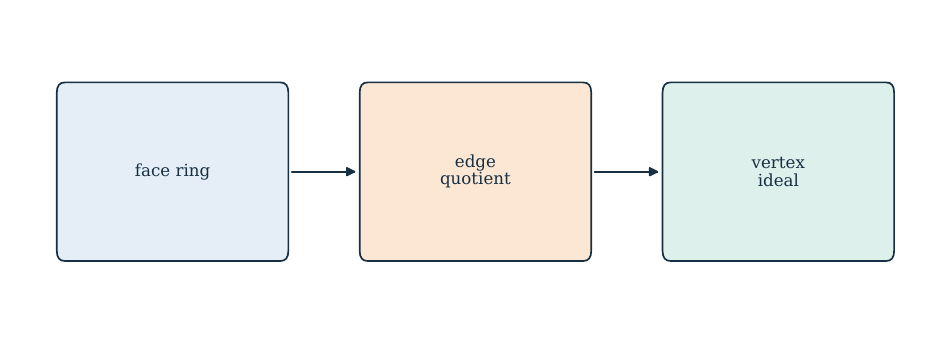}
\caption{Stalks of the spline sheaf over faces of a triangulated disk.}
\label{fig:stalks}
\end{figure}

Our starting point is Yuan's sheaf framework for splines \citep{YuanSheaf2026}. Fix $d$ and regard the face poset of $K$ as a lower Alexandrov space. Its open sets are subcomplexes, so restriction to a subcomplex is intrinsic and does not depend on a geometric thickening. On a triangle the degree-$d$ stalk is $R_d$, on an interior edge it is the quotient $R_d/J(e)_d$, and at an interior vertex it is $R_d/J(v)_d$, where the edge and vertex ideals encode the $C^r$ joining conditions. The quotient maps are the restriction maps. A section is consequently a compatible family of classes on all faces, and the triangle components recover the piecewise polynomials. This gives, as illustrated schematically in \cref{fig:stalks}
\[
H^0_{\mathrm{pr}}(K;\Sspl_d^r)\cong\Gamma(K,\Sspl_d^r)\cong S_d^r(K,p).
\]
The face-poset description is useful for two reasons. It is finite at every degree, and it does not assume a dual cell decomposition. A dual complex may be introduced later when one wants to compare with the classical chain model, but it is not part of the definition of the obstruction.

The first structural question is how to glue sections. Let $K=U\cup V$ be a cover by subcomplexes and put $Y=U\cap V$. The cover and its overlap are shown in \cref{fig:cover}. The sheaf axiom gives a short exact sequence of complexes and hence a Mayer--Vietoris long exact sequence. The map at degree zero is the concrete restriction-difference map
\[
\phi_d:H^0(U,\Sspl_d^r)\oplus H^0(V,\Sspl_d^r)
\longrightarrow H^0(Y,\Sspl_d^r),
\qquad (s_U,s_V)\longmapsto s_U|_Y-s_V|_Y.
\]
We keep the acyclicity assumption explicit throughout. When $H^1(U,\Sspl_d^r)=H^1(V,\Sspl_d^r)=0$ for the fixed degree $d$, the five-term part of Mayer--Vietoris identifies the global spline space with $\ker\phi_d$ and the first obstruction with $\coker\phi_d$. If only the displayed $H^1$ vanishing is available, the same five-term formula is used and no vanishing of higher groups is inferred. Thus a geometric jump is a rank drop of a finite restriction matrix only on a parameter region where the three section dimensions stay fixed.

The second question is how this obstruction relates to the BSS complex. The cofactor and BSS constructions package the same edge ideals and vertex relations in a relative cellular chain complex \citep{Billera1988,BilleraRose1991,SchenckStillman1997a,SchenckStillman1997b}. After choosing a regular dual-cell decomposition, fixing orientations, and imposing the connected-link, relative-surjectivity, and hereditary-incidence hypotheses, the relative first sheaf cohomology is identified with the degree-$d$ first BSS homology. On a disk with the standard relative-boundary convention, $H_2$ is the spline space and $H_0$ vanishes, so the Euler characteristic gives
\[
\dim S_d^r(K,p)-L_d^r(K,p)=\dim H_1(Q_\bullet)_d
 =\dim H^1_{\mathrm{rel}}(K;\Sspl_d^r).
\]
The equality is therefore a comparison theorem under a stated dual-cell hypothesis. The face-poset sheaf still computes the finite obstruction when no such dual model has been selected, but one should then refrain from identifying it with a particular chain group without specifying the comparison map.

A third issue is degree stability. Suppose that $K$ is assembled through a filtration
$X_0\subset X_1\subset\cdots\subset X_m=K$,
where $X_i=X_{i-1}\cup U_i$ and $Y_i=X_{i-1}\cap U_i$. Under $H^1(U_i,\Sspl_d^r)=0$, Mayer--Vietoris gives a short exact sequence only after also requiring the restriction map $H^1(X_{i-1},\Sspl_d^r)\to H^1(Y_i,\Sspl_d^r)$ to vanish. Under these two hypotheses the new term is the restriction cokernel
\[
 C_i(d)=\coker\bigl(H^0_{\mathrm{abs}}(X_{i-1};\Sspl_d^r)\oplus H^0_{\mathrm{abs}}(U_i;\Sspl_d^r)\to H^0_{\mathrm{abs}}(Y_i;\Sspl_d^r)\bigr).
\]
For a boundary-directed chain we impose these hypotheses at every step. This is the sheaf version of leaf elimination. If the overlap restriction is surjective, then $C_i(d)=0$ and that piece contributes no new obstruction. In general, the $C_i(d)$ form the successive quotients of a vector-space filtration of the degree-$d$ group $H^1_{\mathrm{abs}}(K;\Sspl_d^r)$. This is a separate filtration for each $d$ and is not asserted to be an $R$-module filtration. It bounds the final nonzero correction by the largest degree in which one of them survives. When the graded relative correction module
\[
 M_{\mathrm{corr}}(K,p,r)=\bigoplus_{d\ge0}H^1_{\mathrm{rel}}(K;\Sspl_d^r)
\]
is finite length, its regularity is the last nonzero degree. Under the extension-by-zero boundary convention, the absolute and relative groups agree, so the correction has vanished in every degree at least $\reg M_{\mathrm{corr}}+1$. This one-degree shift is recorded explicitly because regularity conventions for BSS homology and for the relative sheaf obstruction differ by the endpoint of the grading.

The motivation can now be summarized in three points. We want a local-to-global language that is independent of a chosen dual complex, an explicit matrix whose rank detects a jump after the relevant dimensions are fixed, and a stability statement that explains how boundary pieces stop contributing. The paper makes the following contributions.
\begin{enumerate}[label=(\roman*)]
\item We define the truncated spline sheaf on the lower Alexandrov face poset from edge and vertex ideals, prove the global-section identification, and state precisely which part of the construction uses a relative-boundary convention.
\item We derive the Mayer--Vietoris sequence for a two-subcomplex cover and the rank formulas under the required acyclicity hypothesis. The restriction-difference matrix is described directly in terms of the quotient maps between the stalks.
\item We compare the first sheaf obstruction with the degree-wise BSS homology after a dual-cell identification. This separates the intrinsic sheaf computation from the additional choice needed to call it a BSS chain model.
\item We prove the boundary-filtration lemma, identify the successive restriction cokernels, and relate the last correction degree to the regularity and stabilization threshold of the finite-length obstruction module.
\item We give an exact rational workflow for quotient matrices, determinantal jump ideals, and geometric admissibility tests, and use the cited exceptional families as benchmarks rather than as new classification theorems.
\end{enumerate}

The scope is deliberately limited. All main statements are finite-dimensional and degree-wise. The cover formulas retain their vanishing hypotheses, the BSS comparison retains its dual-cell hypothesis, and the stability estimate is conditional on controlling the boundary restriction cokernels. The 2026 papers of Yuan, Wu, Deng, and Zheng are arXiv preprints at the time of writing. We use their examples as external benchmarks and do not claim a universal description of jump loci or a universal regularity bound.

The surrounding literature includes the classical dimension and homology papers, commutative-algebra approaches, cellular-sheaf methods, and finite-element systems that motivate the present conventions \citep{Billera1988,BilleraRose1991,BilleraRose1992,SchenckStillman1997a,SchenckStillman1997b,Schenck1997,Schenck1997Reflexive,Schenck2003,Schenck2016,SchenckStillmanYuan2020,StillmanYuan2019,MourrainVillamizar2013,DiPasquale2012,DiPasqualeYuan2024,YuanHomology2019,YuanThesis2021,Yuzvinsky1992,Curry2018,Christiansen2010,ChristiansenGillette2016,ChristiansenHu2018,Bredon1997,Hartshorne1977,Eisenbud1995,deBoor2001,LaiSchumaker2007,MorganScott1975,AlfeldSchumaker1987,AlfeldSchumaker1990,Hong1991,Tohaneanu2005,SorokinaSchenck2019,ToshniwalDiPasquale2021,StoltzLocal2025,StoltzSite2026,WuZhengDengMorganScott2026,WuDengC2Landscape2026,WuDengUniversal2026}.

\section{Polynomial spline sheaves on a face poset}
\subsection{Finite face-poset and relative conventions}
Write $P(K)$ for the finite face poset of $K$, ordered by $\sigma\leq\tau$ when $\sigma$ is a face of $\tau$. We use the lower Alexandrov topology, so an open set is a down-set and therefore a subcomplex. Let $P(\partial K)\subset P(K)$ be the boundary subposet. All constructions below are degree-wise. The graded stalk module is denoted by $\Sspl^r=\bigoplus_{d\geq0}\Sspl_d^r$, its degree-$d$ piece is finite-dimensional, and every restriction map preserves degree.

For a finite sheaf $\mathcal F$ on the lower Alexandrov face poset, the primal cellular cochain convention reverses geometric dimension:
\[
C^q_{\mathrm{pr}}(K;\mathcal F)=\bigoplus_{\sigma\in K_{2-q}}\mathcal F(\sigma),
\qquad
C^q_{\mathrm{pr}}(K,\partial K;\mathcal F)=C^q_{\mathrm{pr}}(K;\mathcal F)/C^q_{\mathrm{pr}}(\partial K;\mathcal F).
\]
For $\eta\in K_{1-q}$, the differential is
\[
(\delta^q_{\mathrm{pr}}a)_\eta=
\sum_{\substack{\sigma\in K_{2-q}\\\eta<\sigma}}[\sigma:\eta]\,\rho_{\sigma\eta}(a_\sigma),
\]
where $\rho_{\sigma\eta}$ is the quotient restriction from the higher-dimensional face to its face and $[\sigma:\eta]$ is the oriented incidence sign. Thus $\delta^0_{\mathrm{pr}}$ is the triangle-to-edge map and $\delta^1_{\mathrm{pr}}$ is the edge-to-vertex map. This is the cochain complex associated with the chain convention $Q_2\to Q_1\to Q_0$ after degree reversal. For a finite regular face poset, this reversed cellular complex is the standard cellular resolution of the lower-Alexandrov sheaf. Consequently its cohomology is the derived sheaf cohomology, so $H^q_{\mathrm{pr}}(K;\mathcal F)=H^q_{\mathrm{abs}}(K;\mathcal F)$ by the cellular model used here. The second complex is the relative complex. Equivalently, one may use the extension-by-zero cellular complex on the interior cells. We write $H^q_{\mathrm{pr}}(K,\partial K;\mathcal F)$ for its cohomology. The ordinary global-section statement below concerns $H^0_{\mathrm{pr}}(K;\Sspl_d^r)$, while the BSS comparison uses the relative complex and the standard relative-boundary convention.

We distinguish
\[
H^q_{\mathrm{abs}}(K;\Sspl_d^r):=H^q_{\mathrm{pr}}(K;\Sspl_d^r),
\qquad
H^q_{\mathrm{rel}}(K;\Sspl_d^r):=H^q_{\mathrm{pr}}(K,\partial K;\Sspl_d^r).
\]
The two groups are related by the long exact sequence of the pair. In particular,
\[
H^0(K;\Sspl_d^r)\to H^0(\partial K;\Sspl_d^r)\to H^1_{\mathrm{rel}}(K;\Sspl_d^r)\to H^1_{\mathrm{abs}}(K;\Sspl_d^r)\to H^1(\partial K;\Sspl_d^r).
\]
Thus the natural map from relative to ordinary first cohomology is an isomorphism only under the stated boundary hypotheses, for example when the first boundary group vanishes and the restriction on $H^0$ is surjective.
With the extension-by-zero boundary stalks adopted in this paper, the boundary complex is zero and the two groups are canonically identified. The long exact sequence is retained because it records exactly what must be checked if a nonzero boundary-stalk convention is substituted.

We use the word \emph{acyclic} only for explicit vanishing of the groups displayed in a hypothesis. No stalkwise quotient-surjectivity argument is used to call $\Sspl_d^r$ flasque. A flasque sheaf would require every section on every open subcomplex to extend to every larger open subcomplex. That property is neither needed nor asserted here.

\subsection{Local ideals and truncated stalks}
Let $R=\R[x,y,z]$ and homogenize the affine plane in the usual way. For an interior edge $e$, let $\ell_e\in R_1$ be a nonzero homogeneous form vanishing on its supporting line. Put
\[
 J(e)=\langle \ell_e^{r+1}\rangle,
 \qquad
 J(v)=\sum_{e\ni v}J(e)
\]
for an interior vertex $v$. At degree $d$, write
\[
 Q_d(e)=R_d/J(e)_d,
 \qquad Q_d(v)=R_d/J(v)_d.
\]
We abbreviate $J_v(d)=J(v)_d$.  Throughout, $L_d^r(K,p)$ denotes the
Schumaker local lower count for the current realization, with its local
vertex-direction multiplicities.  In the cofactor presentation it is the
count obtained before imposing the inter-vertex cycle compatibility; this is
the convention under which the correction term below is stated.
The affine interpretation is that $J(e)$ records the vanishing of the jump through order $r$ across $e$, while $J(v)$ records the simultaneous endpoint compatibility.

\begin{definition}
The degree-$d$ spline sheaf $\Sspl_d^r$ on $P(K)$ is the extension-by-zero boundary sheaf whose stalks on a triangle, interior edge, interior vertex, boundary edge, and boundary vertex are respectively
\[
R_d,\qquad Q_d(e),\qquad Q_d(v),\qquad 0,\qquad 0,
\]
with restriction maps induced by the quotient maps and zero maps into boundary stalks. The relative-boundary complex is the quotient by the boundary subcomplex, equivalently the cellular complex on the interior cells. This extension-by-zero convention handles an interior edge whose endpoints lie on the boundary because its restriction to either boundary vertex is the zero map. No extra boundary-vertex compatibility is imposed.
\end{definition}

The lower Alexandrov open sets are precisely subcomplexes. Hence a section over a subcomplex $A$ is a compatible tuple of local classes on all faces of $A$. The definition is finite-dimensional for every fixed $d$ and does not require a dual cell decomposition. This is one of the advantages of the face-poset construction in \citep{YuanSheaf2026}.

For later comparison, fix orientations on all triangles and interior edges and define the degree-$d$ BSS complex by
\[
Q_2(d)=\bigoplus_{\tau\in K_2}R_d,
\qquad Q_1(d)=\bigoplus_{e\in K_1^\circ}R_d/J(e)_d,
\qquad Q_0(d)=\bigoplus_{v\in K_0^\circ}R_d/J(v)_d.
\]
Its differentials are
\[
(\partial_2 f)_e=[f_{\tau^+}-f_{\tau^-}]_e,
\qquad
(\partial_1 g)_v=\left[\sum_{e\ni v}\varepsilon_{ve}g_e\right]_v.
\]
The relative-boundary convention omits boundary edges and vertices from $Q_1$ and $Q_0$. We separate the hypotheses used below. The hereditary-incidence condition is a paper-specific definition and explicit sufficient condition. It says that every selected subcomplex is closed under faces and that every interior face retains all incident cofaces. It is invoked only in the primal-to-dual bridge and in restrictions that inherit the selected incidence data. It is not an additional hypothesis for the Mayer--Vietoris rank formula or the degree-wise filtration. Connected links are a separate topological hypothesis used to make the dual cells regular and to support boundary-path arguments. Dual-cell regularity is the hypothesis used by the primal-to-dual chain map. Finally, surjectivity of the relative map $\partial_1$ is an independent algebraic hypothesis used only for $H_0(Q_\bullet)=0$. None of these assumptions is being identified with the standard hereditary spline condition without further verification.

Let $D(K)$ be the regular dual CW complex with cells $\tau^*$, $e^*$, and $v^*$ of dimensions $0$, $1$, and $2$. Define the dual-cell sheaf $\mathcal S_D(d)$ by
\[
\mathcal S_D(d)(\tau^*)=R_d,\qquad
\mathcal S_D(d)(e^*)=Q_d(e),\qquad
\mathcal S_D(d)(v^*)=Q_d(v).
\]
For an incidence $\tau^*<e^*$, the restriction is $\rho_{\tau e}:R_d\to Q_d(e)$, $f\mapsto[f]_e$. For an incidence $e^*<v^*$, it is $\rho_{ev}:Q_d(e)\to Q_d(v)$, $[g]_e\mapsto[g]_v$, which is well-defined because $J(e)\subset J(v)$. With oriented dual cells, the cellular cochain differential is
\[
(\delta^0 f)_{e^*}=\sum_{\tau^*<e^*}[e^*:\tau^*]\rho_{\tau e}(f_{\tau^*}),
\qquad
(\delta^1 g)_{v^*}=\sum_{e^*<v^*}[v^*:e^*]\rho_{ev}(g_{e^*}).
\]
The relative complex deletes boundary dual cells, or equivalently quotients by the boundary-cell subcomplex. This fixes the direction of every quotient restriction and the sign convention for the cochain differential.

The primal and dual models are linked before taking cohomology. The identity on the direct-sum factors gives
\[
\Theta_q:C^q_{\mathrm{pr}}(K,\partial K;\Sspl_d^r)\longrightarrow Q_{2-q}(d),
\qquad
\Theta_q((a_\sigma)_\sigma)=(a_\sigma)_\sigma.
\]
With the incidence conventions above, $\Theta_{q+1}\delta^q_{\mathrm{pr}}=\partial_{2-q}\Theta_q$. Thus the primal face-poset cochain complex is the BSS chain complex with reversed degree, and the map $\Psi_q$ below is the composite of this identification with the dual-cell realization.

\begin{proposition}\label{prop:global}
For a triangulated disk with the standard relative-boundary convention,
\[
H^0_{\mathrm{pr}}(K;\Sspl_d^r)\cong\Gamma(K,\Sspl_d^r)\cong S_d^r(K,p).
\]
If, in addition, the hereditary-incidence condition holds, the interior links are connected, the relative map $\partial_1$ is surjective, and the chosen dual cells are regular, there is a degree-reversing chain isomorphism
\[
\begin{aligned}
\Psi_2&:Q_2(d)\to C^0(D(K),\partial D;\mathcal S_D(d)),\\
\Psi_1&:Q_1(d)\to C^1(D(K),\partial D;\mathcal S_D(d)),\\
\Psi_0&:Q_0(d)\to C^2(D(K),\partial D;\mathcal S_D(d)),
\end{aligned}
\]
which sends a class on $\tau$, $e$, or $v$ to the same class on the dual cell $\tau^*$, $e^*$, or $v^*$. With incidence signs induced by the chosen orientations, $\Psi_{q-1}\partial_q=\delta^{q-1}\Psi_q$. Thus $H_{2-q}(Q_\bullet(d))\cong H^q(D(K),\partial D;\mathcal S_D(d))$.
\end{proposition}
\begin{proof}
A section assigns one polynomial class to every maximal triangle. Equality in the quotient on an interior edge says that the difference of the two representatives is divisible by $\ell_e^{r+1}$. This is exactly the $C^r$ joining condition, and the vertex stalks encode simultaneous endpoint compatibility. For the chain map, if $f=(f_\tau)_\tau\in Q_2(d)$, then
\[
(\delta^0\Psi_2f)_{e^*}=\sum_{\tau^*<e^*}[e^*: \tau^*][f_\tau]_e=[f_{\tau^+}-f_{\tau^-}]_e=\Psi_1(\partial_2f)_{e^*}.
\]
Likewise, for $g=(g_e)_e\in Q_1(d)$,
\[
(\delta^1\Psi_1g)_{v^*}=\sum_{e^*<v^*}[v^*:e^*][g_e]_v=\left[\sum_{e\ni v}\varepsilon_{ve}g_e\right]_v=\Psi_0(\partial_1g)_{v^*}.
\]
Regularity of the dual cells and the chosen orientations identify the incidence signs in these formulas. Thus $\Psi_{q-1}\partial_q=\delta^{q-1}\Psi_q$ and the induced homology--cohomology isomorphism is conditional on the stated hypotheses.\end{proof}

Consequently, under exactly these hypotheses,
\[
\begin{aligned}
H^q_{\mathrm{rel}}(K;\Sspl_d^r)
&\xrightarrow{\ \Theta_q\ } H_{2-q}(Q_\bullet(d))\\
&\xrightarrow{\ \Psi\ } H^q(D(K),\partial D;\mathcal S_D(d))
\end{aligned}
\]
is an isomorphism under these hypotheses. Without them, the primal complex remains defined, but no bridge is claimed.

\subsection{The cofactor matrix}
For a disk, choose orientations on interior edges and cycles around interior vertices. With $h=d-r-1$, the smoothing-cofactor presentation gives
\[
f_{\tau^+}-f_{\tau^-}=\ell_e^{r+1}q_e,
\qquad q_e\in\Pcal_h.
\]
The vertex-cycle map is
\[
 A_{d,r}(p):\bigoplus_{e\in K_1^\circ}\Pcal_h
 \longrightarrow \bigoplus_{v\in K_0^\circ}J_v(d),
\quad
(q_e)_e\longmapsto
\left(\sum_{e\ni v}\eps_{ve}\ell_e^{r+1}q_e\right)_v.
\]
The dual graph cycle rank is $|K_1^\circ|-|K_2|+1=|K_0^\circ|$. Thus the vertex cycles give a basis of the disk cycle space.

\begin{theorem}\label{thm:cofactor}
For $d\ge r+1$,
\[
\dim S_d^r(K,p)=\binom{d+2}{2}+|K_1^\circ|\binom{d-r+1}{2}-\rank A_{d,r}(p).
\]
Moreover
\[
\dim S_d^r(K,p)-L_d^r(K,p)
=\sum_{v\in K_0^\circ}\dim J_v(d)-\rank A_{d,r}(p).
\]
\end{theorem}
\begin{proof}
Choose a root triangle. The root polynomial contributes $\binom{d+2}{2}$ parameters. Every interior edge cofactor contributes $\binom{d-r+1}{2}$ parameters. The vertex-cycle equations are necessary and sufficient for path independence in the dual graph. The first formula follows. The local image of the block at $v$ is $J_v(d)$, and subtracting the local image dimensions gives the second formula.\end{proof}

\begin{figure}[!ht]
\centering
\includegraphics[width=.60\linewidth]{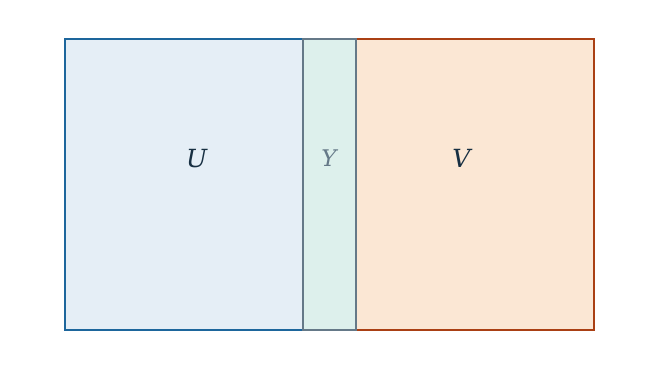}
\caption{A two-piece cover and its overlap.}
\label{fig:cover}
\end{figure}
\begin{figure}[!ht]
\centering
\includegraphics[width=.78\linewidth]{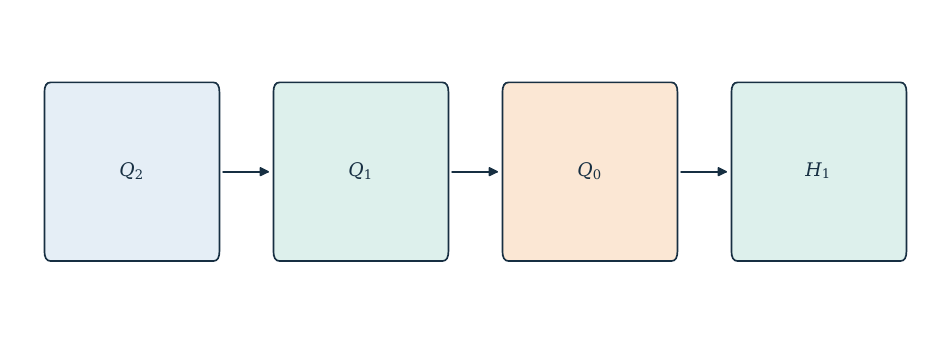}
\caption{The cellular BSS complex and its dual-cell interpretation.}
\label{fig:bss}
\end{figure}
\section{Mayer--Vietoris and the obstruction matrix}
\begin{figure}[!ht]
\centering
\includegraphics[width=.78\linewidth]{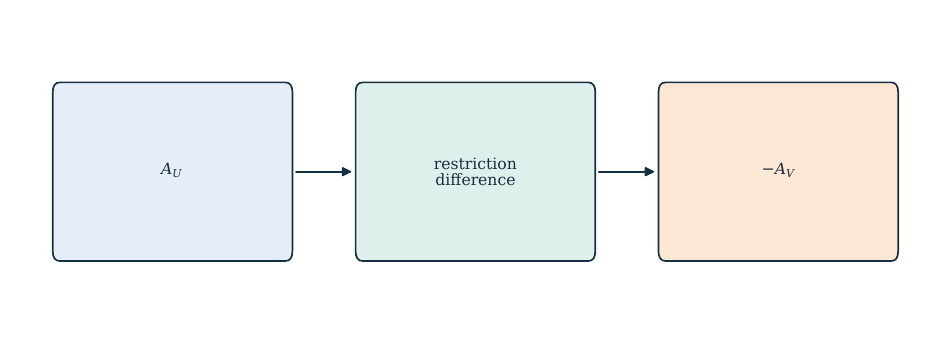}
\caption{Block form of the restriction-difference matrix.}
\label{fig:mvmat}
\end{figure}
\begin{figure}[!ht]
\centering
\includegraphics[width=.78\linewidth]{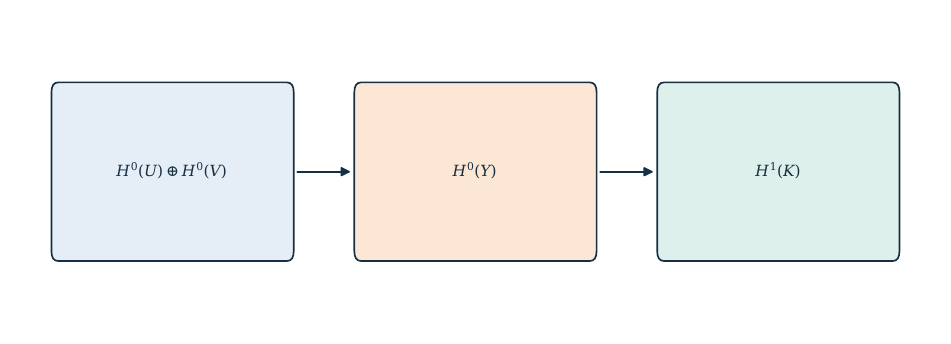}
\caption{The Mayer--Vietoris obstruction sequence.}
\label{fig:exact}
\end{figure}
\subsection{The exact sequence}
Let $K=U\cup V$ be a cover by subcomplexes and put $Y=U\cap V$. The cover and its overlap are shown in \cref{fig:cover}. The sheaf axiom gives the short exact sequence of cochain complexes
\[
0\longrightarrow \Sspl_d^r
\longrightarrow \Sspl_d^r|_U\oplus\Sspl_d^r|_V
\longrightarrow \Sspl_d^r|_Y
\longrightarrow0,
\]
where the last map is the difference of restrictions.

Here is the finite-cell proof of exactness. In each degree, the cellular cochain group is a direct sum over the cells of the relevant subcomplex. The inclusion map sends a cochain on $K$ to its two restrictions. The difference map sends $(a,b)$ to $a|_Y-b|_Y$. Since every cell of $Y$ occurs in both summands, a cochain on $Y$ lifts by placing its value in the $U$ summand and zero in the $V$ summand. Hence the difference map is surjective. Its kernel consists exactly of pairs with equal values on every cell of $Y$, which glue to a unique cochain on $K$. The maps commute with the cellular differential. This is equivalent to using extension by zero for the inclusions of finite subcomplexes, and it avoids any unproved flasque assertion.

\begin{theorem}\label{thm:MV}
There is a long exact sequence for the ordinary complex
\[
0\to H^0_{\mathrm{abs}}(K)\to H^0_{\mathrm{abs}}(U)\oplus H^0_{\mathrm{abs}}(V)
\xrightarrow{\phi_d}H^0_{\mathrm{abs}}(Y)\to H^1_{\mathrm{abs}}(K)\to H^1_{\mathrm{abs}}(U)\oplus H^1_{\mathrm{abs}}(V)\to\cdots.
\]
Assume explicitly that $H^1(U,\Sspl_d^r)=H^1(V,\Sspl_d^r)=0$. Then
\[
0\to H^0_{\mathrm{abs}}(K)\to H^0_{\mathrm{abs}}(U)\oplus H^0_{\mathrm{abs}}(V)
\xrightarrow{\phi_d}H^0_{\mathrm{abs}}(Y)\to H^1_{\mathrm{abs}}(K)\to0.
\]
Consequently,
\[
\dim S_d^r(K,p)=\dim H^0_{\mathrm{abs}}(U)+\dim H^0_{\mathrm{abs}}(V)-\rank\phi_d,
\]
\[
\dim H^1_{\mathrm{abs}}(K)=\dim H^0_{\mathrm{abs}}(Y)-\rank\phi_d.
\]
The rank formula is degree-wise. The same finite-cell proof applies to relative cochains, with every $H^q_{\mathrm{abs}}$ replaced by $H^q_{\mathrm{rel}}$ for the chosen boundary pair. In a parameter family it is used only on a region where the dimensions of every stalk in $U$, $V$, and $Y$ and the dimensions of the relevant degree-zero section spaces are constant.
\end{theorem}
\begin{proof}
The finite-cell argument above gives the short exact sequence of cochain complexes. Its cohomology sequence is the displayed Mayer--Vietoris sequence. Under the stated $H^1$ vanishing, the connecting map has cokernel zero and the five-term segment is exact.\end{proof}

\begin{corollary}\label{cor:jump}
Suppose a family of legal realizations preserves the dimensions of all stalks in $U$, $V$, and $Y$, the two absolute $H^1$ groups in Theorem~\ref{thm:MV} vanish, and the dimensions of $H^0_{\mathrm{abs}}(U)$, $H^0_{\mathrm{abs}}(V)$, and $H^0_{\mathrm{abs}}(Y)$ remain fixed. Then the global spline dimension jumps precisely on the rank-drop locus of $\phi_d$. If a fixed maximal minor is nonzero away from a closed subset, the jump locus is given by the remaining maximal minors.
\end{corollary}

The restriction matrix has the block form shown in \cref{fig:mvmat}, while the resulting exact sequence is summarized in \cref{fig:exact}. The restriction matrix has a block form
\[
\phi_d=\begin{bmatrix}R_{U,Y}&-R_{V,Y}\end{bmatrix},
\]
where each block is assembled from quotient maps between $R_d$, $R_d/J(e)_d$, and $R_d/J(v)_d$. This is the matrix used in our computations.

\subsection{Comparison with BSS homology}
\begin{figure}[!ht]
\centering
\includegraphics[width=.42\linewidth]{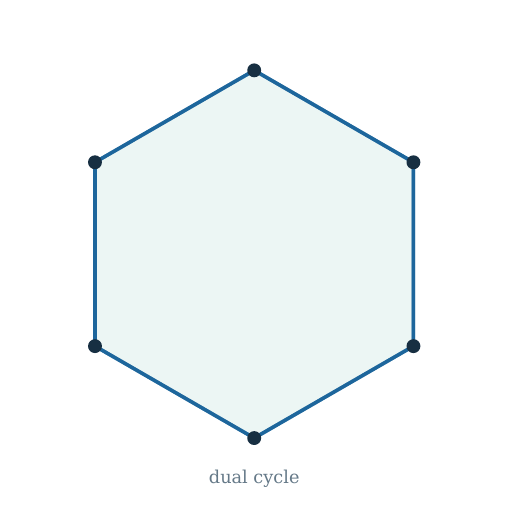}
\caption{Dual cycles around interior vertices.}
\label{fig:cycles}
\end{figure}

Let $Q_\bullet=R_\bullet/J_\bullet$ denote the BSS complex. Its cellular layout is shown in \cref{fig:bss}. On a disk, $H_2(Q_\bullet)_d$ is the spline space and $H_0(Q_\bullet)=0$ in the standard relative-boundary convention. Hence the Euler characteristic gives
\[
E(p):=\dim S_d^r(K,p)-L_d^r(K,p)=\dim H_1(Q_\bullet)_d.
\]
Indeed, $\ker\partial_2$ consists of tuples $(f_\tau)$ for which $f_{\tau^+}-f_{\tau^-}\in J(e)_d$ on every interior edge. These are exactly the $C^r$ joining conditions, so $H_2(Q_\bullet(d))\cong S_d^r(K,p)$. We impose the standard relative BSS surjectivity hypothesis that $\partial_1$ is onto. In regular disk cases this is verified by lifting along an incident edge and moving through the connected link to the relative boundary. Hence $H_0(Q_\bullet(d))=0$. This is the point where the boundary convention and connected links enter the comparison.
The local count in this identity is the Euler characteristic of the relative BSS complex,
\[
L_d^r(K,p)=\dim Q_2(d)-\dim Q_1(d)+\dim Q_0(d).
\]
Writing $N_d=\dim R_d=\binom{d+2}{2}$, this is the explicit local expression
\[
L_d^r(K,p)=|K_2|N_d-\sum_{e\in K_1^\circ}\bigl(N_d-\dim J(e)_d\bigr)
+\sum_{v\in K_0^\circ}\bigl(N_d-\dim J(v)_d\bigr).
\]
This is the Schumaker local count obtained from triangle, edge, and vertex contributions before cycle compatibility \citep{Schumaker1979,Schumaker1984}. Thus no global cycle relation is included in $L_d^r$. Since $H_2(Q_\bullet(d))\cong S_d^r(K,p)$ and $H_0(Q_\bullet(d))=0$, the Euler characteristic identity is
\[
\dim S_d^r(K,p)-L_d^r(K,p)=\dim H_1(Q_\bullet(d)).
\]
The dual-cycle picture is shown in \cref{fig:cycles}. Under the hereditary, connected-link, regular-dual-cell, and relative-boundary hypotheses of Proposition~\ref{prop:global}, the chain map there gives
\[
H_1(Q_\bullet(d))\cong H^1(K,\partial K;\Sspl_d^r),
\qquad
E(p)=\dim H^1(K,\partial K;\Sspl_d^r).
\]
The equality is canonical only after fixing the orientations and degree convention. Without a dual cell decomposition, the face-poset sheaf still computes the finite obstruction, but no identification with an unspecified chain group is used.

\FloatBarrier
\section{Filtrations and stability}
\begin{figure}[!ht]
\centering
\includegraphics[width=.78\linewidth]{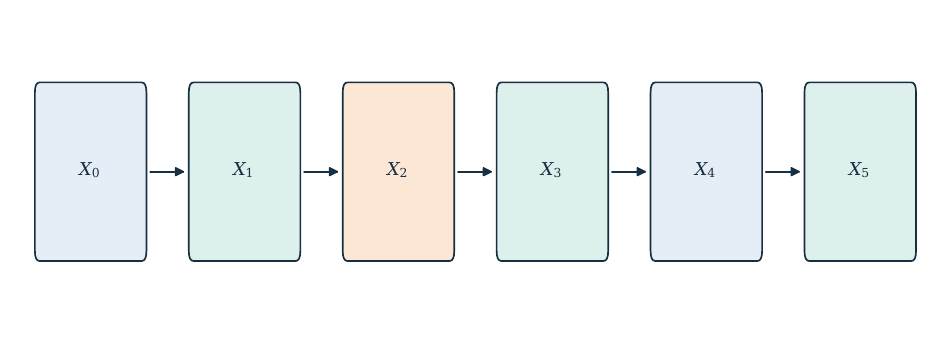}
\caption{A truncated boundary-directed filtration $X_0\subset X_1\subset\cdots\subset X_5$; the displayed chain illustrates one finite segment of the general filtration.}
\label{fig:chain}
\end{figure}
\begin{figure}[!ht]
\centering
\includegraphics[width=.78\linewidth]{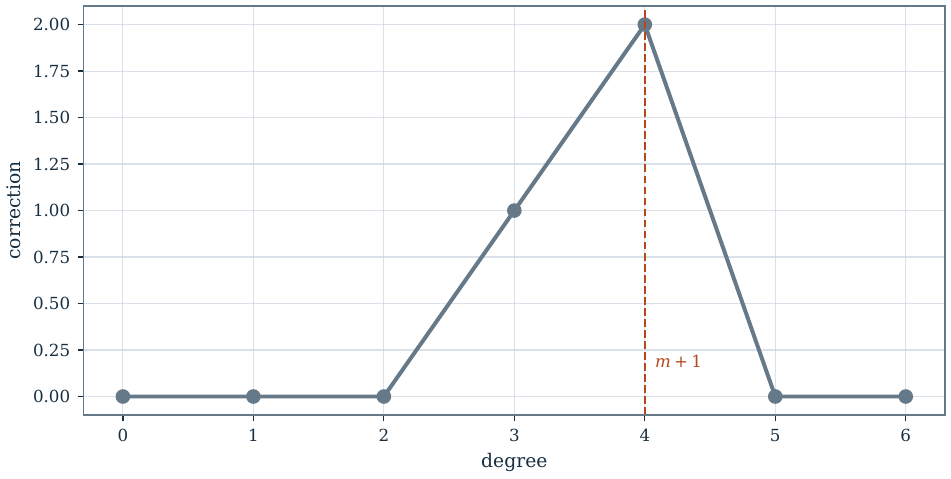}
\caption{Regularity and the one-degree stability shift.}
\label{fig:reg}
\end{figure}
\subsection{Restriction cokernels along a chain}
Let
\[
X_0\subset X_1\subset\cdots\subset X_m=K
\]
be a filtration by subcomplexes. The boundary-directed pattern is shown in \cref{fig:chain}, and the regularity shift appears in \cref{fig:reg}. Put $Y_i=X_{i-1}\cap U_i$ and $X_i=X_{i-1}\cup U_i$. We call it boundary-directed in degree $d$ when, for every $i\in\{1,\ldots,m\}$, $H^1(U_i,\Sspl_d^r)=0$, $Y_i$ is a connected boundary subcomplex of $U_i$, and the restriction map $H^1(X_{i-1},\Sspl_d^r)\to H^1(Y_i,\Sspl_d^r)$ is zero. A leaf step in degree $d$ additionally requires the overlap restriction
\[
H^0(X_{i-1},\Sspl_d^r)\oplus H^0(U_i,\Sspl_d^r)\longrightarrow H^0(Y_i,\Sspl_d^r)
\]
to be surjective. The connected-boundary condition implies $H^1(Y_i,\Sspl_d^r)=0$ in the one-dimensional boundary-arc case, which is a sufficient way to obtain the required zero map. If $U_i$ is a single boundary ear with the extension-by-zero convention, its relative cellular complex has no one-cycle and its boundary stalks are zero, so $H^1(U_i,\Sspl_d^r)=0$ in every degree. More general pieces require the displayed vanishing as an explicit hypothesis. Define
\[
C_i(d)=\coker\bigl(H^0(X_{i-1},\Sspl_d^r)\oplus H^0(U_i,\Sspl_d^r)\to H^0(Y_i,\Sspl_d^r)\bigr).
\]

\begin{proposition}\label{prop:chain}
Fix $d\ge0$ and assume, for every $i\in\{1,\ldots,m\}$, that $H^1(U_i,\Sspl_d^r)=0$ and that the restriction map $H^1(X_{i-1},\Sspl_d^r)\to H^1(Y_i,\Sspl_d^r)$ is zero. Then, for every such $i$, the Mayer--Vietoris sequence gives an exact sequence
\[
0\longrightarrow C_i(d)\longrightarrow H^1(X_i,\Sspl_d^r)\longrightarrow \ker\!\left(H^1(X_{i-1},\Sspl_d^r)\to H^1(Y_i,\Sspl_d^r)\right)\longrightarrow0.
\]
If, in addition, $H^1(X_0,\Sspl_d^r)=0$, then $H^1(K,\Sspl_d^r)$ has a filtration, as a vector space for this fixed degree $d$, whose successive quotients are the $C_i(d)$. We use the convention $\max\varnothing=-\infty$. In particular, for each such $d$,
\[
H^1(K,\Sspl_d^r)=0\quad\mathrm{whenever}\ C_i(d)=0\ \mathrm{for\ all}\ i.
\]
If the hypotheses hold for every degree, then the last nonzero correction degree satisfies
\[
\sup\{d\ge0:H^1(K,\Sspl_d^r)\ne0\}
\le
\sup_{1\le i\le m}\sup\{d\ge0:C_i(d)\ne0\},
\]
with the right-hand side equal to $-\infty$ when every $C_i$ is zero.
\end{proposition}
\begin{proof}
Apply the finite-cell Mayer--Vietoris sequence to $X_i=X_{i-1}\cup U_i$. Since $H^1(U_i,\Sspl_d^r)=0$ for this fixed $i,d$, the relevant part is
\[
H^0(X_{i-1})\oplus H^0(U_i)\to H^0(Y_i)\to H^1(X_i)\to H^1(X_{i-1})\longrightarrow H^1(Y_i).
\]
The image of the connecting map is canonically $C_i(d)$, while exactness identifies the image of $H^1(X_i)$ in $H^1(X_{i-1})$ with the kernel of the restriction map to $H^1(Y_i)$. This proves the displayed exact sequence. Under the zero-map condition the kernel is all of $H^1(X_{i-1})$, and induction gives the filtration and the degree bound.\end{proof}

\begin{remark}
A leaf step has $C_i(d)=0$ by definition and contributes no new first cohomology. This is the precise leaf-elimination condition. A boundary-directed chain gives a stability bound only after the restriction cokernels have been computed or bounded and after the zero-map condition has been checked. The statement does not assert a universal bound depending only on the combinatorial length of the chain.
\end{remark}

\subsection{Regularity convention}
Let
\[
M_{\mathrm{abs}}(K,p,r)=\bigoplus_{d\ge0}H^1_{\mathrm{abs}}(K;\Sspl_d^r),
\qquad
M_{\mathrm{rel}}(K,p,r)=\bigoplus_{d\ge0}H^1_{\mathrm{rel}}(K;\Sspl_d^r).
\]
The Mayer--Vietoris rank formula uses $M_{\mathrm{abs}}$ unless it is explicitly applied to relative cochains. The BSS comparison and the Schumaker correction use the relative obstruction module
\[
M_{\mathrm{corr}}(K,p,r):=M_{\mathrm{rel}}(K,p,r).
\]
By the long exact sequence of the pair, $M_{\mathrm{abs}}$ and $M_{\mathrm{corr}}$ agree only under the boundary isomorphism hypotheses stated above. Because the ideals and all restriction maps are homogeneous, either module is graded over $R$ whenever the cohomology is taken in the compatible graded sheaf complex. Finite generation and finite length are additional hypotheses, not consequences of the face-poset definition. If $M_{\mathrm{corr}}(K,p,r)$ is finitely generated and has zero-dimensional graded support, then it has finite length and
\[
\reg M_{\mathrm{corr}}=\max\{d:(M_{\mathrm{corr}})_d\ne0\}
\qquad\text{when }M_{\mathrm{corr}}\ne0.
\]
We set $\reg 0=-\infty$. Thus the last degree with a nonzero Schumaker correction is $\reg M_{\mathrm{corr}}$ when $M_{\mathrm{corr}}\ne0$, while the smallest degree from which all corrections vanish is $\reg M_{\mathrm{corr}}+1$. If $M_{\mathrm{corr}}=0$, every correction vanishes and the stabilization threshold is taken to be $0$. The shift is essential when comparing regularity conventions for $H_1(Q_\bullet)$ and the relative sheaf obstruction.

\begin{figure}[!ht]
\centering
\includegraphics[width=.78\linewidth]{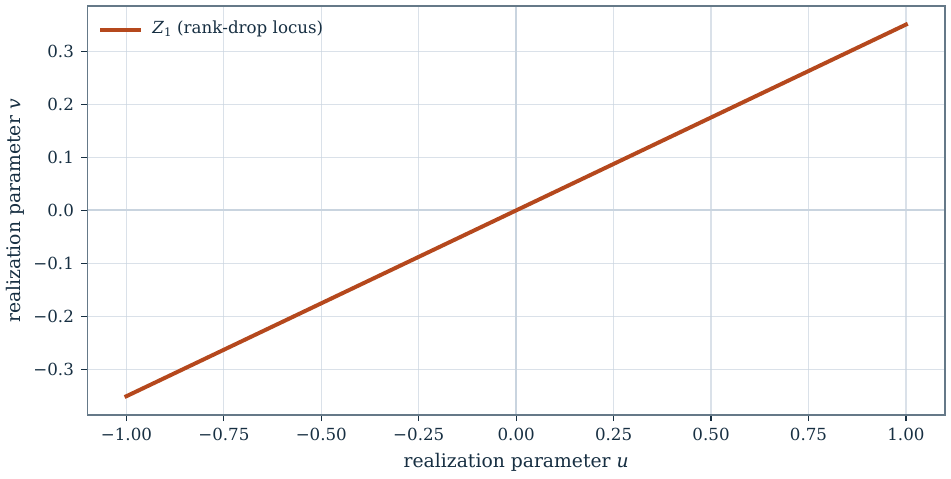}
\caption{A positive-dimensional jump locus. The red line is the rank-drop set $Z_1$ on which the first rank condition drops.}
\label{fig:line}
\end{figure}
\FloatBarrier
\section{Geometric examples and exact computations}
The numerical computations in this section were carried out on a standard desktop computer using Python with rational arithmetic. The positive-dimensional pattern is shown in \cref{fig:line}.
\begin{figure}[!ht]
\centering
\includegraphics[width=.78\linewidth]{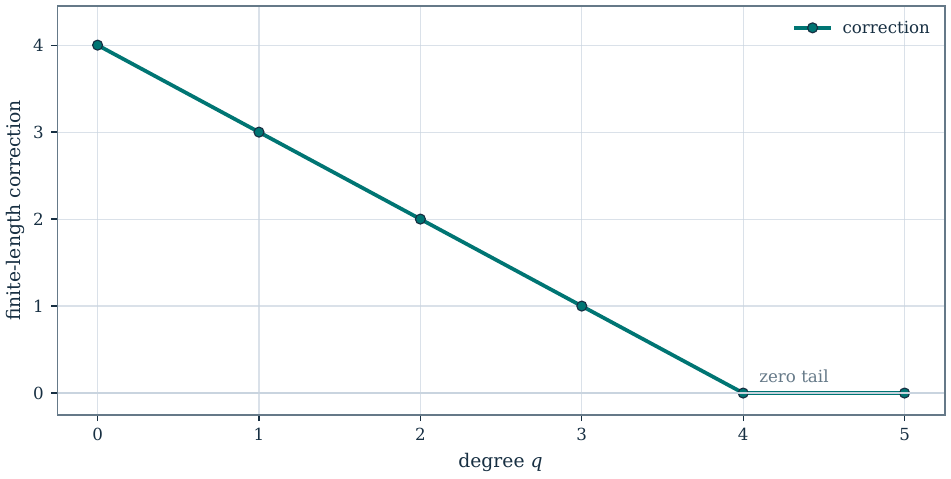}
\caption{Illustrative finite-length correction module. The line records the values $4,3,2,1,0,0$ in degrees $q=0,\ldots,5$ and makes the zero tail explicit.}
\label{fig:hilbert}
\end{figure}
\subsection{The Wu--Deng cubic family}
For the 18-triangle family, the smoothing-cofactor calculation reported by Wu--Deng gives
\[
\dim S_3^1(\mathcal T(t))=
\begin{cases}
34,&t=1/5\text{ or }3/83,\\
33,&t\in(-3/4,24/55)\setminus\{1/5,3/83\}.
\end{cases}
\]
At $3/83$ one local block drops rank because the central four-star has two supporting lines. At $1/5$ all local blocks have full row rank, but the global compatibility matrix has a one-dimensional defect. This is a benchmark preprint result, not a new theorem of the present paper. We quote the main theorem statement of Wu--Deng, arXiv:2609.02424v1, Theorem 1.1, and the related two-dimensional classification from Zheng--Deng--Wu, arXiv:2611.12996v1, Section 6.1. The complete 18-triangle coordinate data are not supplied in this article, so the displayed values are quoted benchmark values rather than an independent theorem of the present paper. The example illustrates why local direction counts alone cannot detect the global obstruction \citep{WuDengCubic2026,ZhengDengWu2026}.

\subsection{The quintic line segment}
For a twelve-triangle $C^2$ quintic family obtained by subdividing a triangle of the Yuan--Stillman configuration, the local direction counts stay fixed and the dimension has the form
\[
\dim S_5^2=53+\mathbf 1_{\{13h-5k+10=0\}}.
\]
The exceptional set is an open line segment inside the legal triangle, as reported in Zheng--Deng--Wu, arXiv:2611.12996v1, Section 6.1 \citep{ZhengDengWu2026}. This is also a cited benchmark because the complete external family data are not supplied in this article. It illustrates that a jump locus need not be zero-dimensional.

\subsection{A reproducible matrix protocol}
\begin{figure}[!ht]
\centering
\includegraphics[width=.78\linewidth]{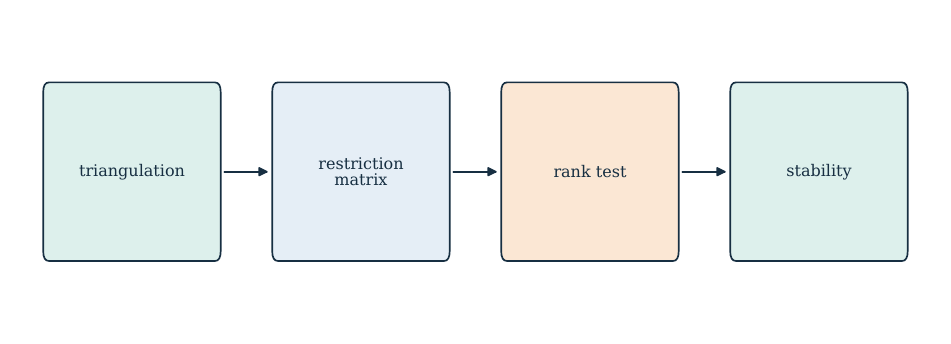}
\caption{Exact computational workflow.}
\label{fig:workflow}
\end{figure}

The correction profiles are illustrated in \cref{fig:hilbert}. All coordinate calculations in this paper use the following protocol.
\begin{enumerate}
\item Store every edge form as an unnormalized homogeneous linear form.
\item Assemble quotient and restriction matrices over $\mathbb Q$ whenever the coordinates are rational.
\item Compute ranks by exact fraction-free elimination.
\item Form minors only after imposing the legal orientation chamber.
\item Saturate jump ideals by the products that exclude zero-area triangles and forbidden edge intersections.
\item Compare the sheaf matrix, the cofactor matrix, and the Bernstein--Bézier joining matrix whenever all three are available.
\end{enumerate}
The workflow is summarized in \cref{fig:workflow}. This prevents spurious roots introduced by slope denominators or by clearing factors that vanish only on degenerate realizations.

\FloatBarrier
\section{Conclusion and outlook}
The main output is a degree-wise obstruction mechanism. Under the stated fixed-degree assumptions $H^1(U_i,\Sspl_d^r)=0$ for each relevant $i,d$, together with fixed section dimensions, a two-piece cover reduces a jump to a rank drop of its restriction-difference matrix. Under the separate hereditary-incidence, connected-link, relative-surjectivity, and regular-dual hypotheses, the relative obstruction is identified with $H_1(Q_\bullet)_d$ and hence with the Schumaker correction. For a boundary-directed filtration satisfying the same acyclicity assumptions and the zero restriction maps for each relevant $i,d$, every degree has a vector-space filtration by restriction cokernels, with surjective overlap restrictions removing the corresponding contribution. If the relative correction module $M_{\mathrm{corr}}$ is finitely generated with finite length, its last nonzero degree is its regularity and stabilization starts at $\reg M_{\mathrm{corr}}+1$.

The limitations are the displayed acyclicity, boundary, duality, and regularity hypotheses, together with the fixed-dimension requirement in the rank criterion. The cited Wu--Deng and Zheng--Deng--Wu families are benchmarks rather than classifications. Future work should characterize comparison without a preferred dual complex, bound boundary cokernels, and analyze simultaneous motion of several interior vertices.

\FloatBarrier
\begingroup\sloppy\hbadness=10000
\bibliographystyle{unsrtnat}
\bibliography{references}
\endgroup
\end{document}